\documentclass[acmtog,nonacm]{acmart}

\usepackage{amsmath}
\usepackage{booktabs}
\usepackage{multirow}
\usepackage{graphicx}
\usepackage{algorithm}
\usepackage{algpseudocode}
\usepackage{xcolor}
\usepackage{microtype}

\newcommand{\diag}{\mathrm{diag}}
\newcommand{\dhat}{\hat{d}}
\newcommand{\algcomment}[1]{\hfill{\color{teal!70!black}\footnotesize$\triangleright$\;#1}}

\begin{document}

\title{GPU Multigrid Preconditioning for Mixed Variational FEM with Frictional Contact}

\author{Sirui Liang}
\affiliation{%
  \institution{University of California, Los Angeles}
  \country{USA}}
\author{Yunuo Chen}
\affiliation{%
  \institution{University of California, Los Angeles}
  \country{USA}}
\author{Yin Yang}
\affiliation{%
  \institution{University of Utah}
  \country{USA}}
\author{Chenfanfu Jiang}
\affiliation{%
  \institution{University of California, Los Angeles}
  \country{USA}}


\begin{abstract}
\begingroup
\setlength{\emergencystretch}{1.7em}

We present MixedMG, a GPU multigrid preconditioner
for Mixed-Stretch FEM with frictional contact.
At each Newton iteration, we locally eliminate the
stretch variables and Lagrange multipliers and apply
multigrid to the resulting displacement system.
As the material deforms, interpolation weights computed
at rest may introduce spurious strain into rigid motions.
To address this, we reuse the element rotations already
available from the mixed formulation to update the
interpolation weights while retaining a fixed set of
coarse vertices. The updated interpolation reproduces
infinitesimal rigid motions in the current configuration
and is used to coarsen the elastic, contact, and
friction terms.

For heterogeneous solids, we augment the preconditioner
with the rigid modes of individual stiff regions to
capture relative motions across compliant joints.
Our experiments demonstrate nearly mesh-independent
PCG iteration counts and robust convergence over a wide
range of material stiffnesses. Compared with a sparse
direct solver, MixedMG substantially accelerates time
stepping on large meshes, with speedups that persist
when initialization is included. We further demonstrate
simulations involving large stiffness contrasts,
frictional self-contact, and localized plastic
deformation while retaining the full finite element
discretization.\par

\endgroup
\end{abstract}

\begin{teaserfigure}
  \centering
  \includegraphics[width=\textwidth]{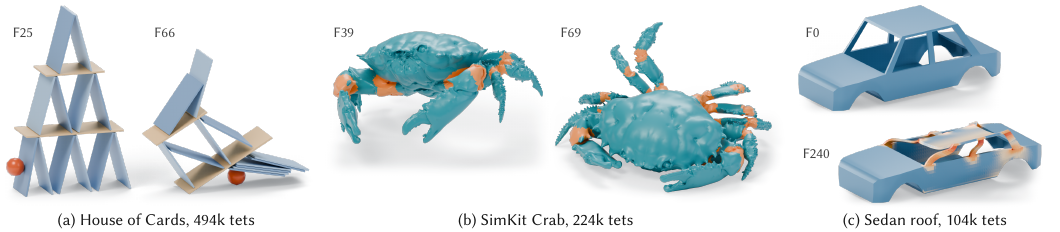}
  \vspace{-4pt}
  \caption{(a) A ball strikes a stack of fourteen 10\,GPa cards. (b) The crab's teal shell is \(10^5\) times as stiff as its orange joints. As the legs fold, different parts of the shell come into contact. (c) A dent remains in the sedan roof after the platen retracts.}
  \label{fig:teaser}
\end{teaserfigure}

\maketitle

\section{Introduction}
\label{sec:intro}

\begingroup
\setlength{\emergencystretch}{1.7em}
Simulating stiff deformable solids remains a computational challenge in computer graphics, particularly in the presence of frictional contact and large material stiffness contrasts. Affine body dynamics~\cite{Lan2022ABD} offers an efficient representation for stiff objects whose motion is well approximated by an affine transformation. However, even very stiff materials can exhibit localized deformation, such as the permanent dent in the sedan roof in Figure~\ref{fig:teaser}c. Capturing such behavior motivates retaining the full finite element discretization, even in highly stiff regions.

Mixed-Stretch FEM~\cite{Trusty2022MixedFEM} improves the convergence of Newton's method for stiff materials and large time steps by treating element stretches as independent variables. This formulation introduces six stretch variables and six Lagrange multipliers per tetrahedron. All twelve can be eliminated locally at each Newton iteration, leaving a global linear system for the free nodal displacements. The superlinear cost of sparse direct factorization makes repeated solves increasingly expensive as the mesh resolution grows. Frictional contact further complicates the problem, as changes in the active contact set can alter the sparsity pattern and limit the reuse of symbolic analysis across Newton iterations.

To address these challenges, we develop a GPU multigrid preconditioner for the condensed displacement system and use it within a preconditioned conjugate gradient (PCG) solver. A central challenge in designing a multigrid method for elasticity is constructing a coarse space that accurately represents low-energy deformation modes. This is particularly important for stiff materials, where even small strains introduced by interpolation can incur substantial elastic energy. Infinitesimal rigid motions are especially relevant in this regard, as they leave the stretch of every element unchanged.

The displacement field of an infinitesimal rigid rotation depends on the current configuration of the mesh. Consequently, interpolation weights that reproduce rigid motions in the rest configuration may lose this property as the mesh deforms. Consider the twisted bar in Figure~\ref{fig:square_bar}. Under an infinitesimal rigid rotation about an axis through the marked vertex \(i\), its displacement should vanish, while each of its four neighboring coarse vertices undergoes a displacement \(\delta x_j=\omega\times(x_j-x_i)\). As the relative positions of these vertices change during twisting, interpolation weights computed at rest can produce a nonzero displacement at \(i\), introducing spurious strain into an otherwise rigid motion.

MixedMG updates the interpolation weights at each level while retaining the same coarse vertices, which we call \emph{anchors}, throughout the simulation. Building on prior work on rotating shape functions~\cite{Chen2018NumericalCoarsening} and rigid motion reproduction~\cite{Chen2019RefinableBasis}, we formulate the interpolation update as a constrained least-squares problem. Among all interpolation rows that reproduce infinitesimal rigid motions in the current configuration, we seek the one closest in Frobenius norm to the locally co-rotated rest-pose interpolation row. The local rotations are readily available from the element rotations computed by Mixed-Stretch FEM.

In heterogeneous solids, large stiffness contrasts can give rise to additional low-energy modes. For example, the legs of the crab in Figure~\ref{fig:teaser}b can rotate almost rigidly relative to the shell, with most of the strain confined to the soft joints. Such relative motions cannot be represented by the six rigid modes of the entire body. Following prior work on deflation for composite materials~\cite{Jonsthovel2013RBM}, we augment our multigrid preconditioner with a rigid-mode correction that assigns a separate set of rigid modes to each connected region of stiff material.

As the crab's legs fold and slide against one another, frictional contact introduces additional couplings between regions that are far apart along the mesh. We incorporate frictional contact using Incremental Potential Contact (IPC)~\cite{Li2020IPC}. Since both the barrier and lagged friction potentials depend only on vertex positions, their contributions enter the displacement system without modifying the local elimination or recovery of the mixed variables. We incorporate the corresponding Hessians into both the Galerkin coarse operators and the rigid-mode correction.

We evaluate MixedMG across a range of mesh resolutions, material stiffnesses, and frictional contact scenarios. As we refine the Armadillo from 26k to one million tetrahedra, the average PCG iteration count remains nearly constant, while the speedup over a sparse direct solver increases from \(3.95\times\) to \(12.91\times\) excluding initialization. We further demonstrate that MixedMG can accommodate large deformations, evolving frictional contact, and material stiffness contrasts of up to five orders of magnitude in dynamic simulations, while retaining the full finite element discretization.\par
\endgroup

\section{Related Work}
\label{sec:related}
\begingroup
\setlength{\emergencystretch}{1.7em}

\paragraph{Mixed finite elements.}
Mixed-Stretch FEM~\cite{Trusty2022MixedFEM} treats element stretches as independent variables. Subspace Mixed FEM~\cite{Trusty2023SubspaceMFEM} restricts nodal displacements to a subspace spanned by skinning eigenmodes. Daviet et al.~\shortcite{Daviet2024NIFE} and Johnson et al.~\shortcite{Johnson2026MixedWarp} use GPU conjugate gradient solvers for mixed FEM on evolving implicit domains and contact-adaptive meshes, respectively. For nearly incompressible solids, MiNNIE~\cite{Ruan2024MiNNIE} applies GPU multigrid to a coupled displacement--pressure system. MixedMG preconditions the displacement system that remains after local elimination of stretches and multipliers, retaining all free nodal degrees of freedom.

\paragraph{Multigrid and deflation.}
Galerkin multigrid projects the fine-scale elastic operator onto successively coarser spaces~\cite{Xian2019,Lu2025FastGalerkinMG}. MixedMG uses a Galerkin V-cycle with Chebyshev smoothing~\cite{Adams2003Smoothing} to precondition each PCG iteration. Trusty et al.~\shortcite{Trusty2025SMS} use a hierarchy within the nonlinear solver, computing a search direction in affine and material-aware subspaces and refining it in the full space.

Rigid motions guide interpolation in algebraic multigrid for elasticity~\cite{Vanek1996SA,Olson2011EnergyMin}. Nesme et al.~\shortcite{Nesme2009} use a co-rotational formulation for composite elements. Chen et al.~\shortcite{Chen2018NumericalCoarsening} express tensor-valued shape functions in local rotating frames. Chen et al.~\shortcite{Chen2019RefinableBasis} enforce rigid motion reproduction at rest by minimizing the change to a sparse basis in Frobenius norm. We impose the constraints in the current configuration and measure the change from the locally co-rotated rest row.

For composite materials, J{\"o}nsth{\"o}vel et al.~\shortcite{Jonsthovel2012DPCG,Jonsthovel2013RBM} use the rigid modes of connected material regions for deflation. We assign each connected stiff region its own rigid modes and solve jointly for their amplitudes through a balanced correction~\cite{Mandel1993BDD,Tang2009TwoLevel}.

\paragraph{Frictional contact.}
GPU solvers for Incremental Potential Contact (IPC)~\cite{Li2020IPC} include GIPC~\cite{Huang2024GIPC}, Stiff-GIPC~\cite{Huang2025StiffGIPC}, and AGIPC~\cite{Wang2026AGIPC}. Stiff-GIPC extends the multilevel additive Schwarz (MAS) preconditioner of Wu et al.~\shortcite{Wu2022MASPNCG} by incorporating mesh connectivity. We use this variant in our comparisons. MixedMG includes the barrier and friction Hessians in both the Galerkin coarse operators and the rigid-mode correction.

\endgroup

\section{The Mixed-Stretch Displacement System}
\label{sec:theory}

For a tetrahedron $e$ with deformation gradient $F_e(x)=\mathbf{R}_e S_e$, let $s_e$ denote the six independent entries of a symmetric stretch tensor. Mixed-Stretch FEM~\cite{Trusty2022MixedFEM} imposes the constraint $c_e(x,s_e)=0$ that this tensor equal the polar stretch $S_e$. With lumped mass $M$ and time step $\Delta t$, the BDF1 update minimizes
\begin{equation}
  E(x, s) = \tfrac{1}{2}\|x - \tilde x\|_M^2 + \Delta t^2 \sum_e V_e\, \Psi(s_e)
  \quad \text{s.t.} \quad c(x, s) = 0,
  \label{eq:ip}
\end{equation}
where $\tilde x=x^n+\Delta t\,v^n+\Delta t^2 M^{-1} f_{\mathrm{ext}}$, $V_e$ is the rest volume, and $\Psi$ is the Stable Neo-Hookean energy density. We omit second derivatives of the constraints and solve the approximate Newton system
\begin{equation}
  \begin{bmatrix}
    M & 0 & J^\top \\
    0 & H & G \\
    J & G & 0
  \end{bmatrix}
  \begin{bmatrix} \Delta x \\ \Delta s \\ \Lambda^{+} \end{bmatrix}
  =
  -\begin{bmatrix} g_x \\ g_s \\ g_d \end{bmatrix}.
  \label{eq:kkt}
\end{equation}
Here $g_x=\nabla_x E$, $g_s=\nabla_s E$, $g_d=c(x,s)$, and $\Lambda^+$ denotes the updated multipliers. The Jacobian $J=\partial c/\partial x$ includes the derivative of the polar rotation, and $G=\partial c/\partial s$ is diagonal. Each block $H_e$ of $H$ is the positive definite projection of $\Delta t^2 V_e\nabla^2\Psi(s_e)$.

\paragraph{Local condensation.}
The last two block rows of~\eqref{eq:kkt} determine $\Delta s$ and $\Lambda^+$ independently in each tetrahedron once $\Delta x$ is known. Substituting into the first row gives a symmetric positive definite system
\begin{equation}
  (M + K)\Delta x = b,
  \qquad
  K = J^\top G^{-1} H G^{-1} J = \sum_e W_e^\top W_e,
  \label{eq:condensed}
\end{equation}
where $H_e=\mathbf{L}_e\mathbf{L}_e^\top$, $W_e=\mathbf{L}_e^\top G_e^{-1}J_e$, and $b=-(g_x+J^\top\Lambda_0)$ with $\Lambda_0=G^{-1}(H G^{-1}g_d-g_s)$. After the displacement solve, we recover $\Delta s=-G^{-1}(g_d+J\Delta x)$ and $\Lambda^+=\Lambda_0+G^{-1}H G^{-1}J\Delta x$ element by element.

\begin{figure*}[t]
  \centering
  \includegraphics[width=\textwidth]{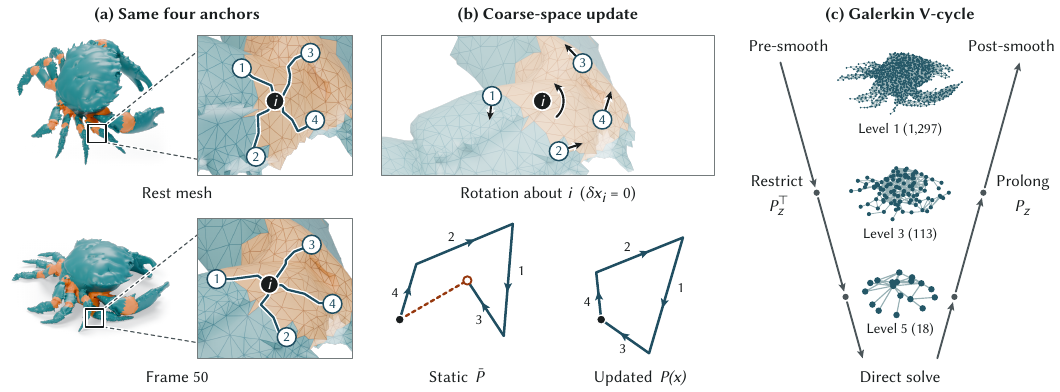}
  \caption{Overview of MixedMG.
(a) Vertex $i$ retains the same four anchors as the
joint deforms.
(b) At frame 50, an infinitesimal rotation about $i$
induces anchor displacements $\delta x_j$ while leaving
$i$ stationary. The polygons show the weighted
displacements $P_{ij}\delta x_j$ drawn head to tail
at the same scale. The dashed gap indicates the
interpolation error with the rest weights $\bar P$.
The updated weights $P(x)$ close the polygon.
(c) The Galerkin V-cycle uses the scaled interpolation
$P_z$ from~\eqref{eq:transfer}. Parentheses indicate
anchor counts at selected levels.}
  \label{fig:coarse_space}
\end{figure*}

\paragraph{Scaling.}
Stacking the blocks $W_e$ gives $W$. We set $D=WM^{-1/2}$ and $d_i=1+(D^\top D)_{ii}$. With the diagonal scaling $\Sigma=\diag(d_i^{-1/2})$, PCG solves
\begin{equation}
  \begin{aligned}
    A_f z &= b_f, \qquad A_f = \Sigma\,(I + D^\top D)\,\Sigma,\\
    b_f &= \Sigma M^{-1/2} b, \qquad \Delta x = M^{-1/2}\Sigma z.
  \end{aligned}
  \label{eq:scaled}
\end{equation}
We apply the elastic part of $A_f$ directly from the element blocks $W_e$. Section~\ref{sec:ipc} describes the additional contact term.

An infinitesimal rigid displacement $v_i=t+\omega\times x_i$ leaves the polar stretch unchanged to first order. Thus $J_e v=0$ and $W_e v=0$ on every element that moves rigidly. By~\eqref{eq:condensed}, if two stiff regions move rigidly relative to one another, only the deforming material between them contributes to $v^\top K v$. Inertia and contact can still oppose this motion.

\section{Multigrid Preconditioning}
\label{sec:coarse}

Rigid motions leave element stretches unchanged, but interpolation weights computed at rest may fail to reproduce these motions as the mesh deforms. MixedMG updates the weights to reproduce rigid motions in the current configuration while keeping the same anchors. For bodies or regions that admit rigid motions under the boundary conditions, we can also accelerate convergence through deflation.

\subsection{Coarse-Space Update and Galerkin V-Cycle}
\label{sec:corotation}
\begingroup
\setlength{\emergencystretch}{1.7em}

\paragraph{Anchors and rest interpolation.}
We choose anchors by farthest-point sampling on the mesh graph, using edge lengths as distances. A multi-source Dijkstra search finds the four nearest anchors of each vertex. These assignments stay fixed as the mesh deforms. Since each anchor is a mesh vertex, we know its current position without interpolation.

An anchor copies its own displacement. For a vertex inside the tetrahedron spanned by its anchors, we set $\bar P_{ij}=w_{ij} I_3$ using barycentric weights $w_{ij}$. These weights reproduce any affine field. Elsewhere, we start with inverse-distance weights on the graph and apply the minimum-norm correction that reproduces rigid motions at rest. The resulting blocks $\bar P_{ij}$ are generally full $3\times3$ matrices.

We repeat this construction on the anchor graph at each coarser level. Coarsening each body separately gives a block-diagonal $\bar P$. The bodies interact through contact (\S\ref{sec:ipc}).

\paragraph{Coarse-space update.}
In Figure~\ref{fig:coarse_space}b, we apply a linearized rotation of $0.01$ radians about the viewing axis through $x_i$ to the four anchors. Since $i$ lies on the axis, its displacement should vanish. At frame 50 the rest weights instead give $\|\sum_j\bar P_{ij}\,\delta x_j\|_2=18.39\,\mu\mathrm{m}$.

For each non-anchor vertex $i$, the coarse-space update projects the locally rotated rest row onto the set of rows that reproduce rigid motions at the current pose. The blocks of $P_i(x)$ solve
\begin{equation}
  \begin{aligned}
  \min_{\{P_{ij}\}_j}\quad
  &\sum_j \big\|P_{ij} - R_i \bar{P}_{ij} R_i^\top\big\|_F^2\\
  \text{s.t.}\quad
  &\sum_j P_{ij} = I_3,\qquad
  \sum_j P_{ij}[x_j - x_i]_\times = 0.
  \end{aligned}
  \label{eq:rigid_projection}
\end{equation}
We compute $R_i=\operatorname{polar}(\sum_{e\ni i} V_e\mathbf R_e)$ from the element rotations already available in Mixed-Stretch FEM. The first constraint reproduces translations. With $[d]_\times v=d\times v$, the second enforces zero displacement at $i$ for any rotation axis through $x_i$. For the rotation in Figure~\ref{fig:coarse_space}b, the sum now vanishes to machine precision.

Centering the anchor offsets reduces~\eqref{eq:rigid_projection} to a solve with their $3\times3$ inertia tensor. Only the values of the four blocks change. Since we impose the constraints at every level, successive interpolations also reproduce rigid motions.

\paragraph{Galerkin V-cycle.}
The interpolation $P_\ell$ at level $\ell$ acts on physical displacements. To use it with $A_0=A_f$ in the scaled coordinates of~\eqref{eq:scaled}, we define
\begin{equation}
  \begin{aligned}
    P_z^{(0)} &= \Sigma^{-1} M^{1/2} P_0\, C_0, \qquad
    P_z^{(\ell)} = C_{\ell-1}^{-1} P_\ell\, C_\ell
    \;\; (\ell \ge 1),\\
    A_{\ell+1} &= P_z^{(\ell)\top} A_\ell P_z^{(\ell)},
  \end{aligned}
  \label{eq:transfer}
\end{equation}
where the diagonal matrices $C_\ell$ normalize the columns without changing their span. The scaling $\Sigma$ cancels in the first coarse operator. In the absence of contact, we assemble
\[
  A_1 = C_0\Big(P_0^\top M P_0
  + \sum_e (W_e P_0)^\top (W_e P_0)\Big) C_0
\]
element by element.

We use Chebyshev smoothing with block Jacobi on the fine level and scalar Jacobi on coarser levels. A Gershgorin row-sum bound gives the upper endpoint $U_\ell$ of the smoothing interval on each level (Table~\ref{tab:params}). With $S$ denoting the fine-level smoother, one symmetric V-cycle applies
\begin{equation}
  B_0 = 2S - S A_f S
  + (I - S A_f)\, P_z^{(0)} B_{c}
  P_z^{(0)\top} (I - A_f S),
  \label{eq:cycle}
\end{equation}
where $B_c$ applies three coarse V-cycles, each ending in a dense direct solve.

\paragraph{Rigid-mode deflation.}
For the cards and the crab we supplement $B_0$ with a balanced correction that solves for the rigid components of the displacement.

A free body admits six rigid modes. Pinning a point leaves three rotations, pinning a line leaves one, and pinning three noncollinear points removes all six. We express the admissible modes in scaled coordinates and collect them in the columns of $Z$.

When $Z$ has at least one column, we factor $\mathcal E=Z^\top A_f Z$ and apply
\begin{equation}
  \mathcal{P}_B = (I - Q A_f) B_0 (I - A_f Q) + Q,
  \qquad
  Q = Z \mathcal{E}^{-1} Z^\top.
  \label{eq:balanced}
\end{equation}
This gives $\mathcal P_B A_f Z=Z$. When we disable deflation or no modes remain, $Q=0$ and PCG uses $B_0$ alone. For example, the pins on the Bunny in \S\ref{sec:eval_trusty} remove all six modes.

\paragraph{Stiff islands.}
\label{sec:heterogeneous}
Following material-based deflation~\cite{Jonsthovel2013RBM}, we use Young's modulus to determine which vertices share a set of rigid modes. Within each body, let $E_{\min}$ be the smallest modulus. We join tetrahedra with $E_e\geq100\,E_{\min}$ whenever they share a vertex. We call each connected component a \emph{stiff island}.

Each island receives its own admissible rigid modes. All remaining vertices form one group per body. The partition determines the support of the columns of $Z$, while the anchors stay fixed. Elasticity and contact couple the groups through $\mathcal E$.

\endgroup

\subsection{Newton Solver with Frictional Contact}
\label{sec:ipc}
\begingroup
\setlength{\emergencystretch}{1.7em}

We add the IPC barrier and lagged Coulomb friction~\cite{Li2020IPC} to~\eqref{eq:ip}. We freeze the friction pairs, tangent frames, and normal loads at $x^n$. Both potentials depend only on positions, so the local elimination is unchanged. With the contact gradients included in $b$ and the contact Hessian $H_{\text{IPC}}$ projected to be positive semidefinite, we solve
\begin{equation}
  (M + K + H_{\text{IPC}})\Delta x = b.
  \label{eq:ipc_system}
\end{equation}
The additional term in $A_f$ is $\Sigma M^{-1/2}H_{\text{IPC}} M^{-1/2}\Sigma$. We keep the elastic scaling $\Sigma$ but use the full $A_f$ to compute the fine smoother's $3\times3$ diagonal blocks and spectral bound.

Two touching cards have disjoint interpolation supports. The off-diagonal blocks in $P^\top H_{\text{IPC}}P$ couple their anchors, and~\eqref{eq:transfer} carries this coupling to coarser levels. The same terms couple the cards' rigid modes in $\mathcal E$, preserving the identity $\mathcal P_B A_f Z=Z$.

\paragraph{Update frequency.}
We update the interpolation and rebuild the Galerkin operators at the first Newton iteration of each time step and at every iteration with active contact (Algorithm~\ref{alg:solver}). When contact ceases, we rebuild once more to remove the contact terms. Otherwise, we reuse the coarse operators and rescale $P_z^{(0)}$ to match the current $\Sigma$. Whenever deflation is enabled, we construct $Z$ at the current Newton iterate, even when we reuse the coarse operators.

\paragraph{Step length and convergence.}
After PCG we recover $\Delta s$ and $\Lambda^+$ in each element. We start with a unit step, capped by additive continuous collision detection~\cite{Li2021CIPC} in contact problems, and halve $\alpha$ until the Lagrangian decreases with $\Lambda^+$ held fixed.

Without contact, we use Eisenstat--Walker forcing~\cite{Eisenstat1996} for PCG and check the Newton decrement or relative energy change after each update. With contact, we require both the scaled and physical relative residuals to meet a fixed PCG tolerance. Before line search, we stop if $\|\Delta x\|_\infty/L\leq\varepsilon_x$ and $\|\Delta s\|_\infty\leq\varepsilon_s$ (Table~\ref{tab:params}), where $L$ is the smallest rest bounding-box diagonal among free bodies. The card trajectory comparison uses the shared stopping rule in \S\ref{sec:eval_ipc}. For elastoplastic materials, we apply J2 return mapping at the end of the time step.

\endgroup

\begin{algorithm}[t]
\caption{Mixed-Stretch time step with optional contact \textbf{[+C]}}
\label{alg:solver}
\small
\begin{algorithmic}[1]
\Require $x^n,v^n,s^n$ and the predicted positions $\tilde x$ from~\eqref{eq:ip}
\State $(x,s)\gets(x^n,s^n)$
\State \textbf{[+C]} Freeze friction pairs, tangent frames, and normal loads at $x^n$
\For{Newton iteration $\nu = 0, \dots, \nu_{\max}-1$}
  \State Factor $F_e=\mathbf R_e S_e$ and condense the system~\eqref{eq:condensed}
  \State \textbf{[+C]} Update barrier pairs and add contact terms~\eqref{eq:ipc_system}
  \State Form $A_f,b_f$ as in~\eqref{eq:scaled} and update the fine smoother
  \If{$\nu=0$ \textbf{or} contact is active \textbf{or} contact just ceased}
    \State Update the interpolation $P(x)$ via~\eqref{eq:rigid_projection} \algcomment{reuse $\mathbf{R}_e$}
    \State Build Galerkin operators~\eqref{eq:transfer} \textbf{[+C]} with $P^\top H_{\text{IPC}} P$
  \Else
    \State Rescale $P_z^{(0)}$ to the current $\Sigma$
  \EndIf
  \State $\mathcal{P} \gets B_0$
  \If{deflation is enabled and admissible modes exist}
    \State Build $Z$ at the current iterate $x$ in scaled coordinates
    \State Factor $\mathcal{E}=Z^\top A_f Z$ and set $\mathcal{P} \gets \mathcal{P}_B$~\eqref{eq:balanced}
  \EndIf
  \State Solve $A_f z=b_f$ by PCG with $\mathcal P$ and recover $(\Delta x,\Delta s,\Lambda^+)$
  \State \textbf{[+C]} \textbf{break} if the contact stopping criteria hold
  \State $\alpha_{\max}\gets 1$ \hspace{1em}\textbf{[+C]} Limit $\alpha_{\max}$ by additive CCD
  \State Backtrack from $\alpha_{\max}$ with $\Lambda^+$ fixed and update $(x,s)$
  \State Without contact, \textbf{break} if the Newton criteria hold
\EndFor
\State $(x^{n+1},s^{n+1})\gets(x,s)$ and $v^{n+1}\gets(x-x^n)/\Delta t$
\State Apply J2 return mapping if plasticity is enabled
\end{algorithmic}
\end{algorithm}

\begin{figure*}[t]
  \centering
  \includegraphics[width=\linewidth]{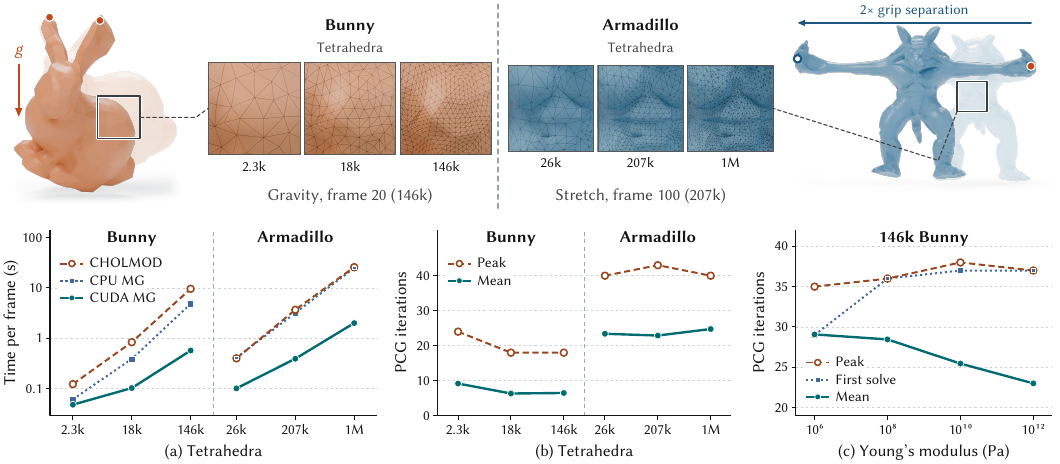}
  \caption{Insets show a surface patch at three resolutions. Silhouettes show the rest poses. Solid dots mark pins and the open circle marks the moving grip in the separate Armadillo stretch test.
(a,b) Mean frame time and CUDA multigrid iterations per solve over 20 frames under gravity.
(c) PCG iterations on the 146k Bunny at a fixed $10^{-6}$ tolerance. Counts span 20 accepted frames at each modulus except $10^{12}$\,Pa, where the solver accepted eight.}
  \label{fig:sec51}
\end{figure*}

\subsection{GPU Implementation}
\label{sec:gpu}

We run PCG and the rigid correction in FP64 and use a separate FP64 operator application to check the residual. Smoothing and interlevel transfers use FP32. For contact scenes, we regularize the coarsest operator in the space of rigid modes of the anchors before attempting dense Cholesky factorization in FP64. We diagonalize each $6\times6$ material Hessian by cyclic Jacobi in FP64 and clamp its eigenvalues to ensure positive definiteness.

The GPU computes the coarse-space update, assembles $A_1$, and coarsens the contact terms. It also performs the BVH broad phase, barrier and friction assembly, additive CCD, and double-double energy reductions. The CPU controls Newton iterations, handles I/O, and factors the small dense matrix $\mathcal E$ when needed. For contact scenes we replace the coarsening threshold in Table~\ref{tab:params} with 60 degrees of freedom (DOFs) per body. This leaves 756 DOFs on the coarsest level of the card stack.

\begin{table}[t]
\centering
\small
\caption{Default settings for MixedMG. $U_\ell$ bounds the spectrum on level $\ell$.}
\label{tab:params}
\begin{tabular}{@{}lp{5.0cm}@{}}
\toprule
Anchors per vertex
& \raggedright 4 \tabularnewline
Coarsest level
& \raggedright $\le 400$ DOFs, dense direct solve \tabularnewline
Fine smoother
& \raggedright $3\times 3$ block-Jacobi Chebyshev, 4 steps on $[U_0/30, U_0]$ \tabularnewline
Coarse smoother
& \raggedright scalar-Jacobi Chebyshev, 4 steps on $[0.1\,U_\ell, U_\ell]$ \tabularnewline
Coarse V-cycles ($B_c$)
& \raggedright $q = 3$ \tabularnewline
Stiff islands
& \raggedright $E_e \ge 100\,E_{\min}$, if $E_{\max}/E_{\min} \ge 100$ \tabularnewline
PCG tolerance
& \raggedright Eisenstat--Walker without contact, $10^{-6}$ to $10^{-4}$ with contact \tabularnewline
Newton (no contact)
& \raggedright Newton decrement ($10^{-10}$) or relative energy change ($10^{-6}$) \tabularnewline
Newton (contact)
& \raggedright $\varepsilon_x=10^{-4}$ (cards and crab) or $10^{-5}$ (sedan), $\varepsilon_s=5\times10^{-5}$ \tabularnewline
\bottomrule
\end{tabular}
\end{table}


\section{Evaluation}
\label{sec:eval}
\edef\MixedSavedStretch{\the\emergencystretch}
\setlength{\emergencystretch}{1.7em}

We evaluate MixedMG on individual Newton systems and
full simulation trajectories, measuring both PCG
convergence and wall-clock time. We run each solver
separately on a workstation equipped with an Intel
Core i9-10920X and an NVIDIA RTX 3090 (24\,GB).
Depending on the experiment, we use 6--16 OpenMP
threads, 1 or 12 OpenBLAS threads, and a single
Eigen thread. All examples use Stable Neo-Hookean
elasticity.

For each trajectory, we report synchronized wall-clock
time over accepted time steps, including assembly,
linear solves, local recovery, and line search.
Unless otherwise stated, we exclude one-time
initialization and file output. For the largest
Armadillo mesh, we also report total runtime including
initialization (\S\ref{sec:eval_trusty}).
In each single-system comparison, all preconditioners
use the same matrix and right-hand side.

\subsection{Mesh Resolution and Uniform Stiffness}
\label{sec:eval_trusty}

We investigate how mesh refinement and increasing material
stiffness affect the convergence of MixedMG. In our gravity
tests, MixedMG exhibits nearly mesh-independent mean PCG
iteration counts and remains robust as Young's modulus
increases by four orders of magnitude
(Figure~\ref{fig:sec51}b,c).

Following Trusty et al.~\shortcite{Trusty2022MixedFEM},
we simulate the Bunny and Armadillo under gravity at
three mesh resolutions each. We pin the vertices in the
top $5\%$ of each model by height, eliminating all six
global rigid modes. MixedMG therefore uses the Galerkin
V-cycle alone, without deflation. We set $\nu=0.45$,
$\rho=1000$\,kg/m$^3$, and $\Delta t=0.0333$\,s.

\paragraph{Mesh refinement.}
We first fix Young's modulus at $E=1$\,MPa and measure
PCG iterations over 20 frames using Eisenstat--Walker
forcing~\cite{Eisenstat1996}.

Refining the Armadillo from 26k to one million tetrahedra
increases the mean PCG count only from 23.4 to 24.8,
despite a nearly $39\times$ increase in element count.
On the Bunny, a $64\times$ increase in element count
reduces the mean from 9.2 to 6.5. Across the three
resolutions, peak iteration counts remain between 40
and 43 for the Armadillo and between 18 and 24 for
the Bunny (Figure~\ref{fig:sec51}b).

\paragraph{Stiffness robustness.}
We next fix the 146k Bunny mesh and vary Young's modulus
from 1\,MPa to 10\,GPa. To isolate the effect of stiffness
on PCG convergence, we replace Eisenstat--Walker forcing
with a fixed relative residual tolerance of $10^{-6}$.

Across four orders of magnitude in Young's modulus, the
mean PCG count decreases slightly from 29.1 to 25.5,
while the peak increases from 35 to 38
(Figure~\ref{fig:sec51}c). MixedMG completes all 20 frames
at each tested modulus up to 10\,GPa, retaining the full
FEM discretization and all free nodal degrees of freedom. We additionally test $E=1$\,TPa, at which MixedMG
accepts eight frames before the Newton line search
stalls at frame~9.

The average number of Newton iterations per frame decreases
from 12.3 at 1\,MPa to 1.65 at 10\,GPa. At 10\,GPa,
the same simulation with CHOLMOD as the displacement
solver fails to converge on frame~9.

\paragraph{Trajectory performance.}
We compare the CPU and CUDA implementations of MixedMG
with CHOLMOD on all six meshes at $E=1$\,MPa.
We change only the displacement solver. CHOLMOD reuses
its symbolic analysis across Newton iterations, while
both implementations of MixedMG use Eisenstat--Walker
forcing. All 18 runs meet the relative energy tolerance
of $10^{-6}$ within 50 Newton iterations per time step.

\begin{table}[t]
  \centering
  \caption{Wall time for 20 frames under gravity at
  $E=1$\,MPa. Direct denotes CHOLMOD. CPU and CUDA denote
  the two implementations of MixedMG. CUDA speedups are
  relative to CHOLMOD. Advance excludes initialization,
  while Total includes initialization for both solvers.}
  \label{tab:hang}
  \small
  \setlength{\tabcolsep}{2.5pt}
  \renewcommand{\arraystretch}{1.10}
  \begin{tabular*}{\columnwidth}
    {@{\extracolsep{\fill}}lrrrrrr@{}}
    \toprule
      & & \multicolumn{3}{c}{20 frames (s)}
        & \multicolumn{2}{c}{CUDA speedup} \\
    \cmidrule(lr){3-5}
    \cmidrule(l){6-7}
    Model & Tets & Direct & CPU & CUDA & Advance & Total \\
    \midrule
    \multirow{3}{*}{Bunny}
      & 2.3k &   2.45 &   1.22 &  0.96
      & $2.56\times$ & $2.11\times$ \\
      &  18k &  16.69 &   7.74 &  2.05
      & $8.15\times$ & $5.92\times$ \\
      & 146k & 191.80 &  96.46 & 11.39
      & $16.84\times$ & $10.90\times$ \\
    \midrule
    \multirow{3}{*}{Armadillo}
      &  26k &   7.96 &   8.19 &  2.02
      & $3.95\times$ & $2.59\times$ \\
      & 207k &  73.41 &  63.75 &  7.83
      & $9.38\times$ & $4.61\times$ \\
      &   1M & 516.72 & 499.84 & 40.02
      & $12.91\times$ & $4.82\times$ \\
    \bottomrule
  \end{tabular*}
\end{table}

The CUDA speedup over CHOLMOD grows with mesh resolution
(Figure~\ref{fig:sec51}a and Table~\ref{tab:hang}).
On the Bunny, the speedup increases from $2.56\times$
to $16.84\times$. On the Armadillo, it increases from
$3.95\times$ to $12.91\times$.

Including one-time initialization, CUDA MixedMG remains
faster than CHOLMOD on all six meshes, with speedups
ranging from $2.11\times$ to $10.90\times$.
On the 1M Armadillo, CUDA MixedMG spends 72.30\,s on
initialization and 40.02\,s on time stepping.
The total runtime is 112.32\,s, compared with 541.72\,s
for CHOLMOD, yielding a $4.82\times$ speedup.

All 18 trajectories complete without element inversions
or pin drift. The maximum distance between corresponding
vertices in the CUDA MixedMG and CHOLMOD trajectories
is $2.12\,\mu$m on the 1M Armadillo. Across all six meshes,
the largest discrepancy is 0.606\,mm on the 146k Bunny.

\begin{figure*}[t]
  \centering
  \includegraphics[width=\textwidth]{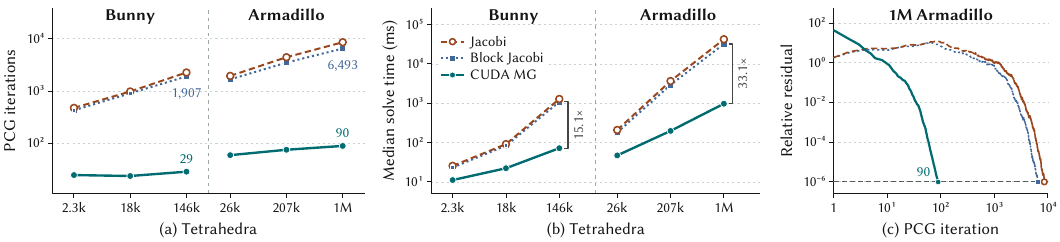}
  \caption{GPU preconditioners on the first Newton system
  under gravity (RTX 3090).
  (a) Iterations to a physical relative residual of $10^{-6}$.
  (b) Median solve time over three runs, including numerical
  setup and the final residual check. Brackets show speedups
  over block Jacobi.
  (c) Residual histories for the 1M Armadillo. The dashed
  line marks the tolerance.}
  \label{fig:sec51inner}
\end{figure*}

\paragraph{Individual linear solves.}
To isolate the cost of the linear solver from the number
of Newton iterations, we save the first Newton system on
each mesh at $E=1$\,MPa. For each preconditioner, we start
PCG from zero and identify the first iteration $k$
satisfying
\[
  \frac{\|b-(M+K)\Delta x_k\|_2}{\|b\|_2}
  \leq 10^{-6}.
\]
We report the median time over three runs of $k$ iterations,
including numerical setup and the final residual check.
CHOLMOD timings include numerical factorization and
triangular solves. We exclude one-time hierarchy
construction, common element preparation, and CPU matrix
assembly.

On the smallest Bunny, CHOLMOD takes 3.37\,ms per solve
compared with 11.15\,ms for CUDA MixedMG. On the 146k
Bunny and the 1M Armadillo, CUDA MixedMG is $8.69\times$
and $3.80\times$ faster than CHOLMOD, respectively.
On the latter, the displacement increments agree to
$9.78\times10^{-9}$ in relative $\ell_2$ norm.

We further compare MixedMG with Jacobi and block Jacobi
on the same GPU (Figure~\ref{fig:sec51inner}).
On the 1M Armadillo, MixedMG reaches the prescribed
tolerance in 90 PCG iterations, compared with 6,493 for
block Jacobi and 8,569 for Jacobi. Replacing block Jacobi
with MixedMG reduces solve time from 32.3\,s to 0.975\,s,
a $33.1\times$ speedup. The corresponding speedup on
the 146k Bunny is $15.1\times$.
\subsection{Effect of the Coarse-Space Update}
\label{sec:eval_ablation}

The first Newton systems in Figure~\ref{fig:sec51inner}
are assembled at rest, where the updated interpolation
$P(x)$ coincides with the rest interpolation $\bar P$.
As the mesh deforms, the rest weights may no longer
reproduce rigid motions. To evaluate the effect of our
coarse-space update, we compare the fixed rest weights
(\emph{Static}) with the solution of
\eqref{eq:rigid_projection} (\emph{Updated}), keeping
the anchors and sparsity pattern identical.

\begin{figure}[t]
  \centering
  \includegraphics[width=\linewidth]{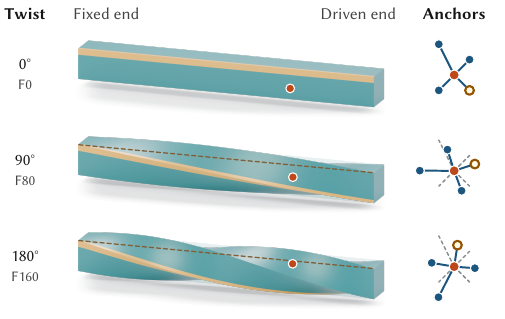}
  \caption{Twisting a bar of 60k tetrahedra. The gold stripe follows the material. At right, the offsets from the marked vertex ($x_0=0.70$\,m) to its four anchors are projected onto the $yz$ plane. The open circle tracks the same anchor in all three poses. Dashed lines mark rest positions.}
  \label{fig:square_bar}
\end{figure}

\paragraph{Twisted bar.}
We clamp one end of a $1\times0.1\times0.1$\,m bar and twist the other through $180^\circ$ (Figure~\ref{fig:square_bar}). At frames 0, 80 and 160 we freeze the operator and apply the same nonzero load in scaled coordinates. We start both solves from zero and independently check the $10^{-6}$ relative residual in the reduced system.

With the rest weights, the PCG count more than doubles by $90^\circ$. Updating the weights keeps it within one iteration of the rest value even at $180^\circ$ (Table~\ref{tab:ablation}).

\begin{table}[t]
\centering
\caption{PCG iterations and loop time for the three poses in Figure~\ref{fig:square_bar}. The cost of updating the weights is excluded.}
\label{tab:ablation}
\small
\setlength{\tabcolsep}{4pt}
\begin{tabular}{@{}lrrrrr@{}}
\toprule
 & \multicolumn{2}{c}{Static} & \multicolumn{2}{c}{Updated} & \\
\cmidrule(lr){2-3} \cmidrule(lr){4-5}
Twist & PCG & ms & PCG & ms & Speedup \\
\midrule
$0^\circ$ & 14 & 18.95 & 14 & 18.91 & $1.00\times$ \\
$90^\circ$ & 30 & 37.46 & 14 & 18.86 & $1.99\times$ \\
$180^\circ$ & 33 & 41.10 & 15 & 20.07 & $2.05\times$ \\
\bottomrule
\end{tabular}
\end{table}

At $180^\circ$ the update speeds up the PCG loop by $2.05\times$. A separate replay with the physical residual criterion of \S\ref{sec:eval_trusty} takes 39.9\,ms with $\bar P$ and 22.5\,ms with $P(x)$, including numerical setup and the final residual check.

\subsection{Frictional Contact in a Collapsing Card Stack}
\label{sec:eval_ipc}

We evaluate MixedMG under frictional contact using a
three-story stack of 14 cards struck by a 10\,GPa ball
(Figure~\ref{fig:teaser}a). The scene contains 494,165
tetrahedra. We set Young's modulus of both the cards
and the floor to either 100\,MPa or 10\,GPa, with
$\Delta t=5$\,ms, $\dhat=0.6$\,mm, and $\mu=0.6$.

We first compare MixedMG with the multilevel additive
Schwarz (MAS) preconditioner used in
Stiff-GIPC~\cite{Huang2025StiffGIPC} on identical
linear systems. We then compare the two solvers over
full simulation trajectories.

\paragraph{Fixed contact systems.}
To isolate preconditioner performance, we extract the
first Newton system of Mixed-Stretch FEM at each frame
listed in Table~\ref{tab:cards_inner}, including both
contact and lagged friction contributions.

Both preconditioners operate on the same linear system
with the same right-hand side and a zero initial guess.
MAS retains its native vertex ordering. We evaluate
the physical relative residual after each PCG iteration
and terminate when it falls below $10^{-4}$. Reported
timings include the PCG loop and residual checks,
excluding preconditioner setup for both methods.

\begin{table}[t]
\centering
\caption{PCG iterations / seconds for the first Newton system of each sampled frame. We capture these systems from MixedMG runs with the Newton stopping rule in \S\ref{sec:ipc}. Times exclude setup.}
\label{tab:cards_inner}
\small
\setlength{\tabcolsep}{3.5pt}
\begin{tabular}{@{}llrrr@{}}
\toprule
Cards & Frame & MixedMG & MAS & Speedup \\
\midrule
100\,MPa & 26 & 36 / 0.276 & 4,530 / 2.849 & $10.34\times$ \\
100\,MPa & 77 & 32 / 0.245 & 6,083 / 3.846 & $15.72\times$ \\
10\,GPa & 26 & 38 / 0.302 & 13,993 / 8.968 & $29.68\times$ \\
\bottomrule
\end{tabular}
\end{table}

Across all three contact systems, MixedMG converges
in 32--38 PCG iterations, compared with 4,530--13,993
for MAS (Table~\ref{tab:cards_inner}).

At frame~26, increasing Young's modulus from 100\,MPa
to 10\,GPa changes the MixedMG iteration count only
from 36 to 38, while the MAS iteration count increases
from 4,530 to 13,993. The corresponding PCG speedup
over MAS grows from $10.34\times$ to $29.68\times$.

\paragraph{Effect of the coarse-space update.}
To assess the importance of the coarse-space update
under frictional contact, we perform an ablation on
the 10\,GPa card stack. At each sampled frame, we solve
the same Newton system with and without the update,
keeping the anchors and all 90 rigid modes fixed
(Table~\ref{tab:cards_refresh}).

Before the stack collapses, the update has little
effect on solve time. At frame~77, it reduces the
PCG count from 190 to 37, yielding a $3.30\times$
speedup including the cost of the update.

\begin{table}[t]
\centering
\caption{Static and updated interpolation on the 10\,GPa stack. Angle is the median card rotation from rest, estimated by rigid fits. Times are medians of three runs including numerical setup and the final $10^{-4}$ residual check. The frame 26 systems here and in Table~\ref{tab:cards_inner} differ because the trajectories used different Newton stopping rules.}
\label{tab:cards_refresh}
\small
\setlength{\tabcolsep}{3.5pt}
\begin{tabular}{@{}lrrrrrr@{}}
\toprule
 & & \multicolumn{2}{c}{Static} & \multicolumn{2}{c}{Updated} & \\
\cmidrule(lr){3-4} \cmidrule(lr){5-6}
Frame & Angle & PCG & ms & PCG & ms & Speedup \\
\midrule
F1 & $0.0^\circ$ & 1 & 119 & 1 & 121 & $0.99\times$ \\
F26 & $0.2^\circ$ & 32 & 303 & 31 & 298 & $1.02\times$ \\
F35 & $4.1^\circ$ & 94 & 652 & 32 & 330 & $1.97\times$ \\
F45 & $13.5^\circ$ & 107 & 735 & 29 & 323 & $2.28\times$ \\
F60 & $34.2^\circ$ & 148 & 930 & 32 & 334 & $2.78\times$ \\
F77 & $69.0^\circ$ & 190 & 1,164 & 37 & 352 & $3.30\times$ \\
\bottomrule
\end{tabular}
\end{table}

\paragraph{Full trajectories.}
Each solver assembles its own linear systems and
retains its native PCG stopping criterion. For a
consistent comparison, we adopt a common Newton
stopping rule. From the second solve of each frame
onward, we terminate before line search if
$\|\Delta x\|_\infty < 0.01L\Delta t$, where
$L=0.8843$\,m is the bounding-box diagonal including
the floor. We compare 110 frames at 100\,MPa and
66 frames at 10\,GPa.

\begin{table}[t]
\centering
\caption{Card stack trajectories with a common Newton stopping rule. Times exclude initialization. Newton counts applied updates. PCG statistics include the last solve in each frame. The last column counts solves that reached the iteration limit.}
\label{tab:cards}
\small
\setlength{\tabcolsep}{2.25pt}
\begin{tabular}{@{}llrrrr@{}}
\toprule
Cards & Method & Time (s) & Newton & PCG mean / peak & Caps \\
\midrule
100 MPa & MixedMG & 711.9 & 1,159 & 23.2 / 37 & 0 \\
F1--110 & Stiff-GIPC & 639.9 & 920 & 1,084 / 5,420 & 0 \\
\midrule
10 GPa & MixedMG & 453.0 & 854 & 19.0 / 37 & 0 \\
F1--66 & Stiff-GIPC & 3,374.6 & 778 & 8,367 / 123,336 & 40 \\
 & Stiff-GIPC + coarse & 206.8 & 875 & 22.3 / 102 & 0 \\
\bottomrule
\end{tabular}
\end{table}

\begin{figure}[!t]
  \centering
  \includegraphics[width=\linewidth]{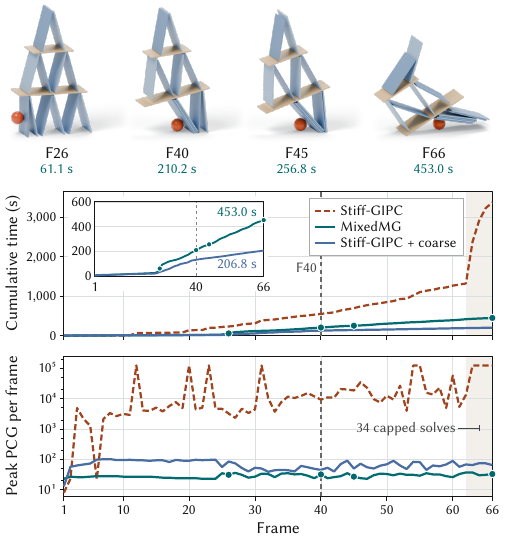}
  \caption{Collapse of the 10\,GPa stack. The dots on the MixedMG curves correspond to the four snapshots above. Times below the snapshots are cumulative. The inset expands the two faster runs. The vertical line marks frame 40. Shading marks frames 62--66, when native Stiff-GIPC reached its PCG limit in 34 solves.}
  \label{fig:stiffgipc_coarse}
\end{figure}

At 100\,MPa, MixedMG takes fewer PCG iterations per solve but needs 26\% more Newton updates. Native Stiff-GIPC finishes first, in 639.9\,s versus 711.9\,s (Table~\ref{tab:cards}).

At 10\,GPa, MixedMG advances 66 frames in 453.0\,s, $7.45\times$ faster than native Stiff-GIPC. MixedMG averages 19.0 PCG iterations per solve, compared with 8,367 for native Stiff-GIPC. Much of the gap opens in the last five frames, which account for 34 of the 40 capped solves in Stiff-GIPC (Figure~\ref{fig:stiffgipc_coarse}). MixedMG completes 110 frames in 765\,s. The card trajectories can diverge after impact. We find no inversions or surface intersections in the saved frames of either solver.

\paragraph{Coarse correction in Stiff-GIPC}
To evaluate the applicability of our coarse space to
primal FEM, we augment the MAS preconditioner in
Stiff-GIPC with the coarse correction $P_0 B_c P_0^\top$,
using $\mathbf R_e=\operatorname{polar}(F_e)$
in~\eqref{eq:rigid_projection}.

On the 10\,GPa card stack, the coarse correction
reduces the runtime over the first 40 frames from
555.5\,s to 131.7\,s ($4.22\times$). The speedup
increases to $16.3\times$ over 66 frames as native
Stiff-GIPC increasingly reaches its PCG iteration
limit (Figure~\ref{fig:stiffgipc_coarse}). The augmented
solver completes all 110 frames in 448.5\,s without
reaching the iteration limit. We observe no element
inversions or surface intersections in the saved frames.

\subsection{Stiffness Contrast and Frictional Self-Contact}
\label{sec:eval_crab}

In the card stack, each card has its own six rigid
modes. The SimKit Crab~\cite{Trusty2023SubspaceMFEM}
consists of a single connected mesh of 224k tetrahedra.
Its soft joints allow the stiff legs to move relative
to the shell, a motion that the six whole-body rigid
modes cannot capture.

We fix the joint modulus at 0.1\,MPa and vary the
shell modulus to investigate the effect of increasing
stiffness contrast. The crab falls onto a 10\,GPa
floor with $\Delta t=5$\,ms, $\dhat=0.6$\,mm,
and $\mu=0.4$.

\begin{figure}[t]
  \centering
  \includegraphics[width=\linewidth]{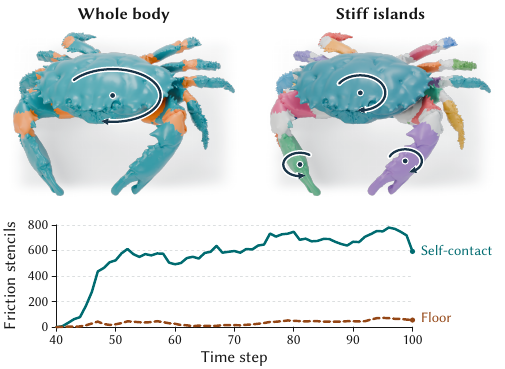}
  \caption{The arrows illustrate rotations admitted
  by the whole-body basis (left) and the stiff-island
  basis (right). Below, the curves separate friction
  stencils within the crab from those involving the
  floor. We count stencils at the start of each step
  for a shell-to-joint stiffness ratio of $10^5$.}
  \label{fig:crab_drop}
\end{figure}

\paragraph{Relative motion at impact.}
We compare whole-body and stiff-island deflation
at the first impact with the floor (frame~40).
Using the third Newton iterate, we vary the shell
modulus while holding the pose, contact Hessian,
and physical right-hand side fixed.

The threshold in \S\ref{sec:heterogeneous} identifies
28 stiff islands (Figure~\ref{fig:crab_drop}).
The remaining soft vertices form a separate group,
giving $29\times6=174$ rigid modes, compared with
six for whole-body deflation.

The benefit of stiff-island deflation grows with
stiffness contrast (Table~\ref{tab:crab}). At a
shell-to-joint stiffness ratio of $10^5$, replacing
the six whole-body modes with 174 regional modes
reduces the PCG iteration count from 985 to 203.
At $10^6$, whole-body deflation reaches the
1,000-iteration limit with a relative residual of
$4.09\times10^{-3}$, while stiff-island deflation
reaches the prescribed tolerance of $10^{-4}$
in 295 iterations.

\begin{table}[t]
  \centering
  \caption{Effect of stiffness contrast on PCG convergence.
  The frozen system at frame~40 compares whole-body
  and stiff-island deflation at a relative residual
  tolerance of $10^{-4}$ with a 1,000-iteration cap.
  Dynamic drops use stiff-island deflation. Mean and
  peak PCG counts cover frames 40--44, and wall times
  cover all 100 frames.}
  \label{tab:crab}
  \small
  \setlength{\tabcolsep}{2.5pt}
  \renewcommand{\arraystretch}{1.10}
  \begin{tabular*}{\columnwidth}
    {@{\extracolsep{\fill}}lrrrrr@{}}
    \toprule
      & \multicolumn{2}{c}{Frozen system}
      & \multicolumn{3}{c}{Dynamic drop} \\
    \cmidrule(lr){2-3}
    \cmidrule(l){4-6}
    Ratio & Body & Islands & Mean & Peak & Time (s) \\
    \midrule
    $10^2$ &  40 &  22 &    -- &  -- &    -- \\
    $10^3$ & 111 &  58 &  75.7 & 110 &   790 \\
    $10^4$ & 394 & 105 & 152.5 & 271 & 1,286 \\
    $10^5$ & 985 & 203 & 250.7 & 523 & 1,991 \\
    $10^6$ & cap & 295 &    -- &  -- &    -- \\
    \bottomrule
  \end{tabular*}
\end{table}

\paragraph{Frictional self-contact during the drop.}
We simulate three 100-frame drops with shell-to-joint
stiffness ratios of $10^3$, $10^4$, and $10^5$,
corresponding to shell moduli of 0.1, 1, and 10\,GPa,
respectively.

To quantify frictional self-contact, we reconstruct
the lagged friction stencils at the beginning of each
time step. A point--triangle or edge--edge stencil
counts as self-contact if all four vertices belong
to the crab.

At step~51 of the $10^5$ drop, 578 of the 609
friction stencils arise from self-contact, with only
31 involving the floor (Figure~\ref{fig:crab_drop}).
Over steps 41--100, self-contact accounts for
94.4--94.5\% of all friction stencil occurrences
across the three drops. Each stencil contributes
equally to these counts regardless of force magnitude.

As the stiffness ratio increases from $10^3$ to
$10^5$, the peak PCG count during impact rises
from 110 to 523 (Table~\ref{tab:crab}). All three
simulations complete 100 frames without detected
surface intersections. We observe local element
inversions in the soft joints after impact, affecting
at most five tetrahedra per frame. At $10^5$, the
first inversion occurs at frame~54.
\subsection{Residual Deformation after Unloading}
\label{sec:eval_sedan}

We extend MixedMG to elastoplastic simulation by adding
an elementwise J2 return mapping at the end of each
time step, leaving the multigrid preconditioner unchanged.

We press a platen tilted by $2^\circ$ into the roof
of a 70\,GPa sedan shell (104,208 tetrahedra,
$\nu=0.33$, $\Delta t=2$\,ms). The platen advances
53.9\,mm by frame~104 and retracts by frame~208.
We repeat the same loading history with and without
plasticity.

\begin{figure}[t]
  \centering
  \includegraphics[width=\linewidth]{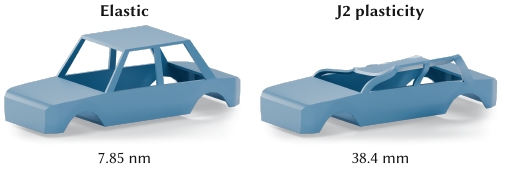}
  \caption{Sedan roof after unloading at frame~240.
  The values give the mean residual drop of the same
  1,392 roof vertices relative to their initial heights.}
  \label{fig:sedan}
\end{figure}

After unloading, the elastic roof recovers its initial
mean height to within 7.85\,nm. With J2 plasticity,
41,126 elements yield, leaving a mean residual
deformation of 38.4\,mm (Figure~\ref{fig:sedan}).
Both simulations complete all 240 frames, with every
accepted linear solve meeting the $10^{-6}$ relative
residual tolerance.

\setlength{\emergencystretch}{\MixedSavedStretch}

\section{Limitations}
\label{sec:limitations}

With active contact, MixedMG rebuilds the Galerkin
operators at every Newton iteration, even when only
a small fraction of the contact pairs change.
Exploiting temporal coherence across Newton iterations
could reduce this overhead.

Our stiff-island construction relies on a fixed
stiffness threshold and mesh connectivity. However,
connectivity alone does not imply rigidity. For example,
two stiff regions sharing a single edge can rotate
relative to one another without inducing strain in
either region. Such motions cannot be captured by
a single set of six rigid modes. A more adaptive
construction of the deflation space could improve
convergence under extreme stiffness contrast.

Finally, convergence of the linear solver does not
guarantee robustness of the nonlinear simulation.
In the Crab example, we observe local element
inversions in the soft joints following impact.
Improving the robustness of the underlying mixed
formulation remains an important direction for
future work.

\section{Conclusion}
\label{sec:conclusion}

We presented MixedMG, a GPU multigrid preconditioner
for the displacement systems arising from Mixed-Stretch
FEM. By reusing the element rotations available in the
mixed formulation, MixedMG updates interpolation weights
on a fixed set of anchors to reproduce rigid motions
in the current configuration. The same interpolation
incorporates contact and friction contributions into
the multigrid hierarchy.

Our experiments demonstrate nearly mesh-independent
mean PCG iteration counts and robustness across four
orders of magnitude in material stiffness. On the
1M Armadillo, MixedMG achieves
a $12.91\times$ speedup over CHOLMOD for time stepping
and a $4.82\times$ speedup including initialization.

Under large deformations and frictional contact,
updating the coarse space substantially improves
convergence as the geometry departs from its rest
configuration. For heterogeneous materials, assigning
independent rigid modes to stiff islands further
accelerates convergence by capturing relative motions
between stiff regions connected by compliant joints.

Together, these results demonstrate the effectiveness
of multigrid preconditioning for mixed FEM across
a range of mesh resolutions, material stiffnesses,
and contact configurations, while retaining the full
finite element discretization.

\bibliographystyle{ACM-Reference-Format}
\bibliography{refs}

\end{document}